\documentclass[journal,10pt]{IEEEtran}
\usepackage[T1]{fontenc}
\usepackage{helvet}
\usepackage{amsmath,amssymb,bm}
\usepackage[nocompress]{cite}
\usepackage{graphicx}
\usepackage[caption=false,font=footnotesize]{subfig}
\usepackage{booktabs,array}
\usepackage{algorithmic}
\usepackage{tikz}
\usetikzlibrary{positioning,arrows.meta,calc}
\usepackage[hidelinks]{hyperref}
\newtheorem{lemma}{Lemma}
\newtheorem{proposition}{Proposition}
\newtheorem{theorem}{Theorem}

\newtheorem{assumption}{Assumption}
\newcommand{\R}{\mathbb{R}}

\newcommand{\E}{\mathbb{E}}

\newcommand{\dd}{\mathrm{d}}
\newcommand{\norm}[1]{\lVert #1\rVert}
\newcommand{\cM}{\mathcal{M}}
\newcommand{\cJ}{\mathcal{J}}

\DeclareMathOperator{\softmax}{softmax}
\begin{document}
\title{Flow-Matching-Based Wireless Video Transmission
With Late-Information Integration}
\author{Jingwen~Fu,~\IEEEmembership{Student Member,~IEEE,}
Ming~Xiao,~\IEEEmembership{Senior Member,~IEEE,}
Mikael~Skoglund,~\IEEEmembership{Fellow,~IEEE,}
and Dong~In~Kim,~\IEEEmembership{Life Fellow,~IEEE}%
\thanks{Jingwen Fu, Ming Xiao, and Mikael Skoglund are with the
School of Electrical Engineering and Computer Science (EECS),
KTH Royal Institute of Technology, 114 28 Stockholm, Sweden
(e-mail: \{jingwenf, mingx, skoglund\}@kth.se).
Corresponding author: Ming Xiao.}%
\thanks{Dong In Kim is with the College of Information and
Communication Engineering, Sungkyunkwan University, Suwon,
South Korea (e-mail: dongin@skku.edu).}}
\maketitle
\begin{abstract}
In real-time wireless video transmission, late data may arrive
after the receiver has begun reconstructing subsequent frames.
Although late data can improve video quality, incorporating them
into the ongoing reconstruction process is challenging for generative receivers
such as those based on flow matching, especially under playback
deadlines and processing-time constraints.
To address this problem, we propose a wireless video framework
that first maps the received representation to a flow position
matched to the channel noise level, then transports it toward
clean video conditioned on previously reconstructed frames.
We call this framework video land-then-transport (Video LTT).
When late data arrive, Video LTT updates cached features
from earlier frames in video time and
uses these features to guide ongoing reconstruction in flow time.
The receiver either continues the current flow or replays it
from an earlier checkpoint.
It selects an action that completes state repair and reconstruction
before the playback deadline and within the processing-time budget.
Our theoretical analysis bounds the trajectory discrepancy
caused by updates to cached features, supports replay checkpoint
selection, and characterizes the probability of timely correction
under packet delay and loss.
Experiments over additive white Gaussian noise and
Rayleigh fading channels demonstrate improved perceptual quality
over the baselines with the same transmitted symbol length.
The results further validate the analysis and quantify how
integrating late information improves the quality of unplayed
video at different processing costs.
\end{abstract}
\begin{IEEEkeywords}
Wireless video transmission, flow matching, generative AI,
semantic communication, temporal coordination.
\end{IEEEkeywords}
\section{Introduction}\label{sec:introduction}
\IEEEPARstart{R}{eal-time} wireless video transmission requires accurate
reconstruction within limited playback time, which is essential
to applications such as remote monitoring and immersive
communication~\cite{deepwive,dvst}. Noise and fading in wireless channels degrade
the received signal. In continuous video streaming, transmission and
reconstruction may overlap in time: the transmitter sends data for new frames,
while the receiver reconstructs frames from the received signals.

Generative-AI based receivers provide a way to recover visual details from
noisy wireless observations~\cite{generativejscc,wvscd,driftdecode}.
Among them, flow matching learns a velocity field that progressively transforms a
noisy representation into clean content~\cite{flowmatching}.
For video, this process also uses information shared across successive
frames~\cite{wan}. In causal generation, earlier reconstructed
frames provide context for the current frames~\cite{selfforcing}.
A flow-matching-based video receiver thus reconstructs the current frames
using both the received observation and cached features
from earlier frames.

\begin{figure}[!t]
\centering
\includegraphics[width=0.85\columnwidth]{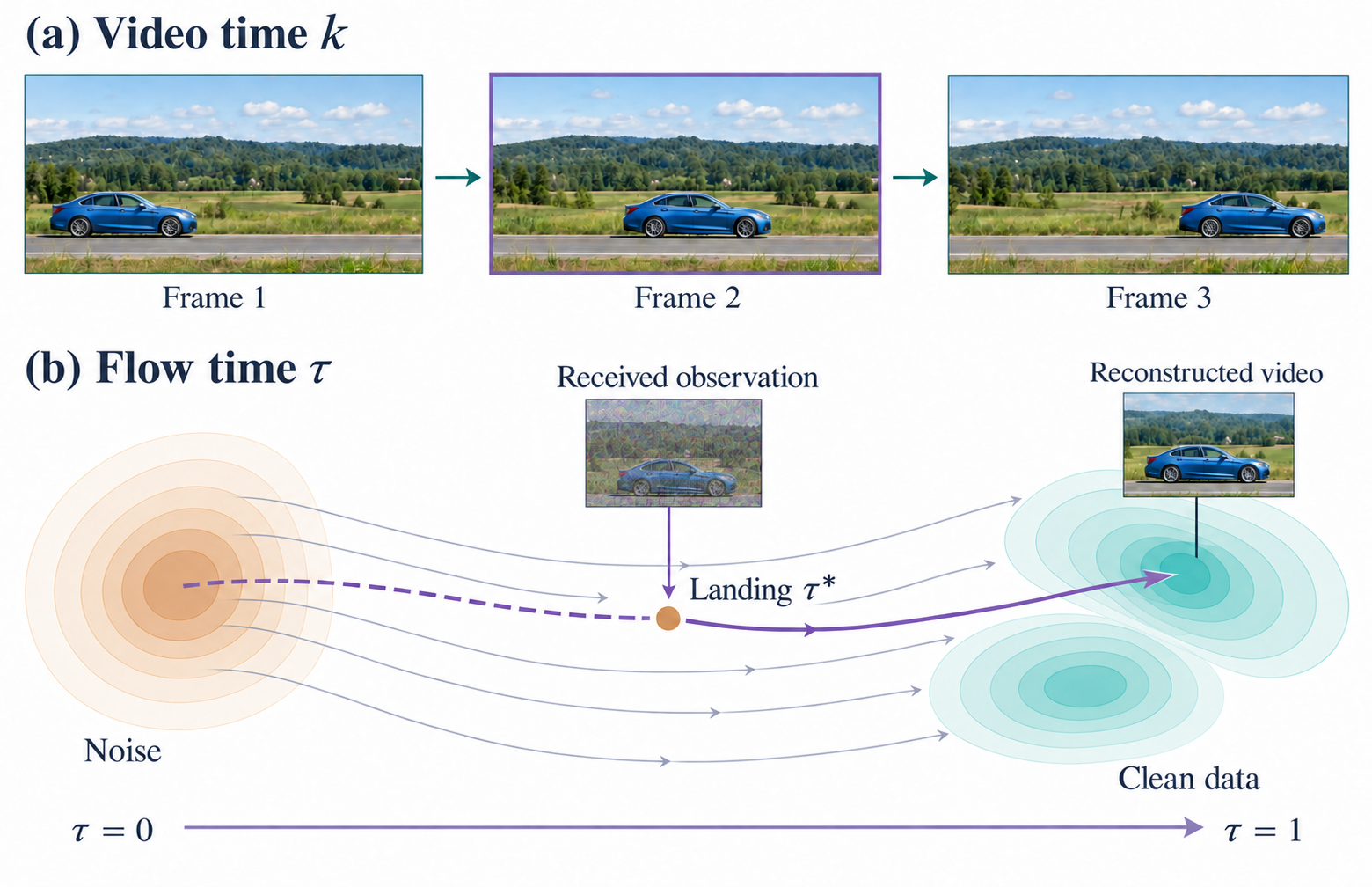}
\caption{Two temporal coordinates. (a) Video time $k$ indexes successive
video units, each containing one or more consecutive frames. (b) Flow time $\tau$
tracks reconstruction from the received observation at $\tau^\star$
to the reconstructed video at $\tau=1$.}
\label{fig:two_temporal_coordinates}
\end{figure}

\begin{figure*}[!t]
\centering
\includegraphics[width=0.86\textwidth]{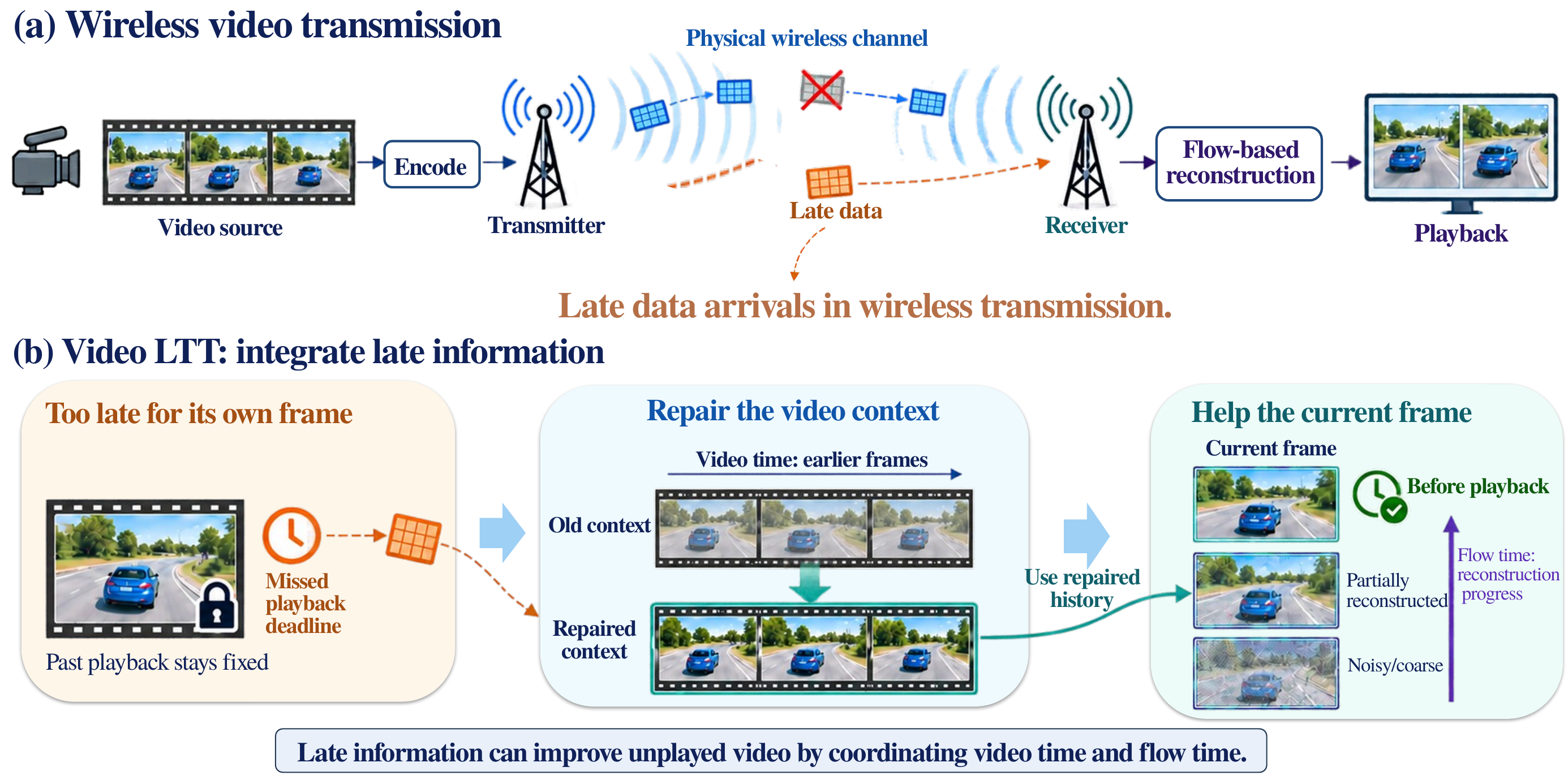}
\caption{Wireless video transmission and late-information integration in Video LTT.
(a) Encoded video traverses a physical wireless channel with noise,
fading, delay, and loss. (b) An observation that misses its own playback
deadline can update cached features and guide the ongoing flow of
an unplayed video unit. Video time orders the preceding video units; flow time
describes reconstruction progress. Previously displayed frames remain fixed. }
\label{fig:temporal_coordination}
\end{figure*}

Reconstruction using these cached features involves two temporal
coordinates, as illustrated in Fig.~\ref{fig:two_temporal_coordinates}.
A video unit contains one or more consecutive frames encoded
and reconstructed together.
\emph{Video time} $k$ indexes successive video units, whereas
\emph{flow time} $\tau$ tracks the reconstruction progress within a unit.
Queuing and transmission scheduling can delay the delivery of data
for a video unit. A complete observation may therefore become available
after the playback deadline of that unit, when the receiver has
moved on to later units.
As shown in Fig.~\ref{fig:temporal_coordination}, such late
observations can still improve the reconstruction of subsequent
video units and are cached for later use.
However, the current reconstruction state was computed using
the earlier frame estimates. Incorporating updated cached
features therefore requires deciding whether to retain this
state or recompute part of the flow, while leaving enough time
to finish reconstruction before playback.

To address this problem, we propose a receiver that coordinates
the repair of cached states in video time with reconstruction
correction in flow time.
Building on land-then-transport (LTT) for wireless image decoding~\cite{ltt},
the receiver first \emph{lands} the received representation at a flow
position matched to the channel noise level, then \emph{transports} it
towards clean video using cached features from earlier video units.
We call the proposed decoding framework
\emph{video land-then-transport} (Video LTT).
When a late observation arrives, Video LTT updates cached features
and decoder states of earlier video units and uses the updated
features as context for the current unit. The receiver can \emph{continue}
from its current reconstruction state or return to an earlier
saved state and recompute the subsequent flow steps using
this corrected context. We refer to the latter operation
as flow \emph{replay}.
The receiver chooses between these actions based on the
combined costs of repairing cached states and reconstructing
the current unit, subject to the playback deadline and
the limit on additional processing time.

The main contributions of the paper are as follows.
\begin{enumerate}
\item \emph{A wireless video transmission framework with video-time and flow-time coordination.}
To the best of our knowledge, this is the first work to coordinate
video time and flow time for late-information integration in
flow-matching-based wireless video receivers. We combine
channel-calibrated flow reconstruction with cached features
from preceding video units and formulate a joint transmission
and playback problem subject to limits on the number of transmitted
complex symbols and additional receiver processing time.

\item \emph{Late-information integration through repair of
cached states and flow replay.}
We design a receiver that repairs dependent cached states in
video order and incorporates the updated features into the
ongoing flow through continuation, partial replay, or full
restart. The receiver selects a feasible correction based on
the combined costs of repairing cached states and reconstructing
the current unit, making late observations useful for unplayed
video before playback and within the allowed additional processing time.

\item \emph{Theory for replay selection and timely correction.}
We bound the trajectory discrepancy caused by updates to cached
features and show how replay reduces this bound. The result
supports selecting the earliest feasible checkpoint.
We also characterize timely-correction probabilities by combining
packet completion statistics with repair and reconstruction costs.

\item \emph{Experimental validation of reconstruction and temporal
coordination.}
Extensive experiments over additive white Gaussian noise (AWGN) and
Rayleigh fading channels demonstrate superior perceptual reconstruction
quality with the same transmitted symbol length. They also validate the
theoretical analysis and show quality gains from late-information integration
before playback and within the allowed additional processing time.
\end{enumerate}

Section~\ref{sec:related} reviews related work.
Sections~\ref{sec:system} and~\ref{sec:receiver} present the system
and receiver. Section~\ref{sec:theory} develops the analysis, followed
by experiments in Section~\ref{sec:results} and conclusions in
Section~\ref{sec:conclusion}. Detailed proofs are given in the appendices.
\section{Related Work}\label{sec:related}

\subsection {Learning-based and Generative Visual Transmission}
As learning-based communication, DeepJSCC~\cite{deepjscc} establishes learned image-to-channel
mappings, with subsequent extensions incorporating
feedback~\cite{deepjsccf} and adaptation to bandwidth~\cite{bandwidth}
and signal-to-noise ratio (SNR)~\cite{adjscc}.
For video transmission, DeepWiVe~\cite{deepwive},
DVST~\cite{dvst}, and MDVSC~\cite{mdvsc} exploit temporal
dependence to improve coding efficiency.

Generative receivers further incorporate visual priors into
reconstruction. For image transmission, generative
JSCC~\cite{generativejscc} uses pretrained image priors,
while CDDM~\cite{cddm} applies diffusion to channel denoising.
DiffJSCC~\cite{diffjscc} and SGD-JSCC~\cite{sgdjscc} use
recovered features to guide generation. For flow-based decoding,
image LTT~\cite{ltt} starts at a matched noise level, while
realization-coupled bridge flow matching~\cite{rcbfm} learns
transport from channel-induced states. Efficient detail recovery
also reduces inference costs~\cite{driftdecode}.
For video transmission, generative models support multi-frame
compensation in WVSC-D~\cite{wvscd}, keyframe recovery and
interpolation~\cite{gscvideo}, and channel-adaptive long-video
generation in AdaGenCom~\cite{adagencom}.
These methods focus on reconstruction from received observations.
Video LTT additionally addresses observations that arrive after
reconstruction of subsequent video units has begun.

\subsection{Causal Video Generation}
Causal generative models provide mechanisms for representing
reconstruction progress and reusing features from earlier
video units. Flow matching~\cite{flowmatching} and rectified
flow~\cite{rectifiedflow} describe continuous transport from
noise to data, providing a basis for flow-based video
generation~\cite{wan}. Diffusion Forcing~\cite{diffusionforcing}
allows different denoising states across sequence positions,
while self-forcing~\cite{selfforcing} uses causal key-value (KV)
caches for autoregressive generation.
Video LTT builds on these mechanisms to coordinate updates to
cached features with continuation or replay along the flow
trajectory.

\subsection{Deadline-Aware Reception}
Reception deadlines determine whether information can still
improve unplayed video. Late retransmissions can improve
reference frames~\cite{rhee}, while rate-distortion optimized
streaming accounts for packet dependencies, deadlines, and
delivery statistics~\cite{rdstreaming}.
For generative semantic communication, latency-aware
transmission and power allocation address delivery and
reconstruction delay~\cite{latencygen}.
Computation-efficient semantic and task-oriented transceivers
also reduce processing requirements~\cite{computationtoc,mhc}.
Video LTT focuses on receiver corrections after late arrivals.
It jointly selects updates to cached states and flow replay
within the remaining playback time and allowed additional
processing time, and analyzes timely-correction probabilities.
\section{System Model and Video LTT Formulation}\label{sec:system}
\begin{figure*}[!t]
\centering
\includegraphics[width=0.9\textwidth,trim=0 1.5mm 0 1mm,clip]{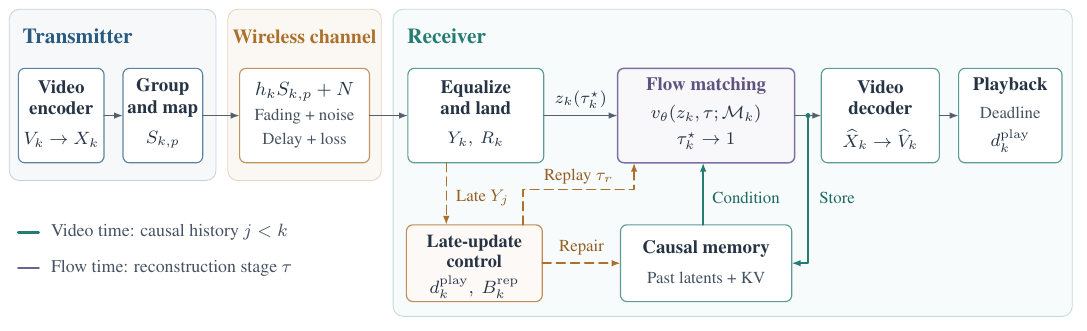}
\caption{Video LTT. The encoder produces latents for wireless
transmission. Flow matching reconstructs clean latents from
received observations before video decoding. Cached features from earlier video units guide the flow reconstruction of the current unit.
Dashed paths show how late observations update cached features
and decoder states, and how the receiver selects flow replay
with the playback deadline and the limit on additional
processing time.}
\label{fig:architecture}
\end{figure*}

Figure~\ref{fig:architecture} shows the Video LTT processing chain:
causal video encoding, wireless transmission, and flow reconstruction
conditioned on cached features from earlier video units. We first
define this processing chain and the receiver memory, then specify
packet arrival and playback constraints.

\subsection{Causal Video Encoding}
At the transmitter side, the source captures RGB frame $I_n$ of height $H$ and width $W$
at time $n\Delta$, where $n$ is the frame index and $\Delta$ is
the frame interval. A \emph{video unit} $V_k$ contains $q_k$
consecutive frames that are encoded and reconstructed together.
The first frame has index $m_k$:
\begin{equation}
 V_k=(I_{m_k},\ldots,I_{m_k+q_k-1}),\qquad
 m_{k+1}=m_k+q_k,                                 \label{eq:sourceunit}
\end{equation}
where $k$ denotes the video-time coordinate; $q_k=1$ gives a
single-frame unit and $q_k>1$ gives a unit containing multiple frames.

A causal encoder $E_\phi$, with parameters $\phi$, maps
$V_k$ and the previous encoder state $\xi_{k-1}^{\rm E}$ to a compressed
latent vector $X_k$ and an updated state $\xi_k^{\rm E}$:
\begin{equation}
 (X_k,\xi_k^{\rm E})=
 E_\phi(V_k,\xi_{k-1}^{\rm E}),\qquad X_k\in\R^{d_k}. \label{eq:encoder}
\end{equation}
Here $d_k$ is the latent dimension, chosen to be even for complex
symbol mapping. The encoder state retains information from preceding
units. We normalize the latents to have unit average power per real
coordinate, i.e., $\E\norm{X_k}^2/d_k=1$, where
$\norm{\cdot}$ is the Euclidean norm and the expectation
is over the source distribution.

\subsection{Transmitted Payload and Channel Observation}
For transmission, we partition $X_k$ into $M_k$ disjoint groups
$X_{k,p}\in\R^{d_{k,p}}$, where $p$ is the group index and
$d_{k,p}$ its even dimension, with $\sum_{p=1}^{M_k}d_{k,p}=d_k$.
For $\ell=1,\ldots,d_{k,p}/2$, group payload $S_{k,p}$ contains
complex symbols formed from pairs of real coordinates:
\begin{equation}
 S_{k,p,\ell}=\sqrt{\frac{P_{\rm tx}}{2}}
 \big(X_{k,p,2\ell-1}+\mathrm iX_{k,p,2\ell}\big),  \label{eq:mapping}
\end{equation}
where $\mathrm i$ is the imaginary unit and $P_{\rm tx}$ is the
average payload-symbol power. Each group is sent once, in one burst.
The received symbol is
\begin{equation}
 Y^{\rm ch}_{k,p,\ell}=h_k S_{k,p,\ell}+N_{k,p,\ell},
 \qquad N_{k,p,\ell}\sim\mathcal{CN}(0,N_0).        \label{eq:channel}
\end{equation}
The channel gain $h_k$ is shared by all symbols of unit $k$.
The noise $N_{k,p,\ell}$ is circularly symmetric complex Gaussian
with variance $N_0$. We consider additive white Gaussian noise
(AWGN) channels with $h_k=1$ and block Rayleigh fading with
$h_k\sim\mathcal{CN}(0,1)$. Fading is independent of the source;
noise samples are independent across symbols and independent of
both the source and fading.

With channel state information (CSI) $h_k$, the receiver divides
each received symbol by $h_k\sqrt{P_{\rm tx}/2}$ and extracts
the real and imaginary parts of the resulting symbol.
Once all groups are available, concatenating these real-valued
coordinates across groups gives the latent observation $Y_k$:
\begin{equation}
 Y_k=X_k+\sqrt{R_k}\epsilon_k,\quad
 R_k=\frac{N_0}{P_{\rm tx}|h_k|^2},\quad
 \epsilon_k\sim\mathcal N(0,\mathbf I_{d_k}).              \label{eq:observation}
\end{equation}
Here $R_k$ is the effective noise variance per normalized latent
coordinate, $\epsilon_k$ is a standard Gaussian vector, and
$\mathbf I_{d_k}$ is the $d_k\times d_k$ identity matrix.
Let $R_{\max}$ denote the maximum effective noise variance
accepted by the receiver for flow reconstruction. If
$R_k>R_{\max}$, the receiver skips reconstruction from $Y_k$
and declares a decoding outage.

The burst for group $p$ of video unit $k$ includes payload
$S_{k,p}$, $n_{k,p}^{\rm pil}$ pilot symbols, and a
$b_{k,p}^{\rm hdr}$-bit header identifying the video
unit, capture times, group, and symbol mapping. With header rate
$r_{\rm hdr}$ bits per complex channel use, the total channel-use
count $n_k$ for unit $k$ is
\begin{equation}
 n_k=\sum_{p=1}^{M_k}
 \left(\frac{d_{k,p}}{2}+n_{k,p}^{\rm pil}
 +\left\lceil\frac{b_{k,p}^{\rm hdr}}{r_{\rm hdr}}\right\rceil\right).
\label{eq:uses}
\end{equation}

\subsection{Channel-calibrated Landing and Conditional Transport}
The receiver reconstructs each unit through two stages of
LTT decoding~\cite{ltt}. The \emph{landing} stage initializes a flow state from the observation
$Y_k$ at a coordinate matched to the effective noise variance $R_k$.
The \emph{transport} stage then evolves this state toward a clean latent,
conditioned on cached features from earlier video units.
The flow model is trained on a path $Z_k(\tau)$ that combines
the clean latent $X_k$ with Gaussian noise:
\begin{equation}
 Z_k(\tau)=\alpha(\tau)X_k+\beta(\tau)\epsilon_k,
 \qquad \tau\in[0,1].                             \label{eq:path}
\end{equation}

The flow coordinate $\tau$ describes reconstruction progress;
$\alpha(\tau)$ and $\beta(\tau)$ control the signal and noise
amplitudes. The conditions $\alpha(1)=1$ and $\beta(1)=0$ make
$\tau=1$ the clean endpoint. Over the supported range of starting
coordinates, $\alpha>0$ and $\beta/\alpha$ decreases strictly
with $\tau$. Matching the ratio $\beta(\tau)/\alpha(\tau)$ to $\sqrt{R_k}$
selects the landing coordinate $\tau_k^\star$.
Here $Z_k(\tau)$ denotes the random latent on the training
path, whereas $z_k(\tau)$ denotes the receiver reconstruction
state. The receiver initializes $z_k(\tau)$ at $\tau_k^\star$
by scaling the observation $Y_k$:
\begin{equation}
 \frac{\beta(\tau_k^\star)}{\alpha(\tau_k^\star)}
       =\sqrt{R_k},\qquad
 z_k(\tau_k^\star)=\alpha(\tau_k^\star)Y_k.         \label{eq:landing}
\end{equation}
With this \emph{channel-calibrated landing}, the initialized
state $z_k(\tau_k^\star)$ matches the conditional distribution
of the training state $Z_k(\tau_k^\star)$ under the conditions
stated in Appendix~\ref{app:landing}.
A lower effective noise variance $R_k$ places $\tau_k^\star$
closer to the clean endpoint $\tau=1$, and vice versa. The transmit power $P_{\rm tx}$ affects $R_k$
and hence the landing coordinate $\tau_k^\star$.
However, the solver configuration determines the number of network
evaluations needed to advance from $\tau_k^\star$ to $\tau=1$.
The learning-based velocity field $v_\theta$, with network parameters
$\theta$, evolves $z_k(\tau)$ toward $\tau=1$, conditioned on
flow memory $\cM_k$ from preceding units:
\begin{equation}
 \frac{\dd z_k}{\dd\tau}
   =v_\theta(z_k,\tau;\cM_k),\qquad
 \widehat X_k=z_k(1).                             \label{eq:ode}
\end{equation}
The endpoint $\widehat X_k$ is the reconstructed latent. The
decoder $G_\phi$, including inverse normalization, converts it to
the reconstructed video unit $\widehat V_k$:
\begin{equation}
 (\widehat V_k,\xi_k^{\rm D})=
 G_\phi(\widehat X_k,\xi_{k-1}^{\rm D}).             \label{eq:decoder}
\end{equation}
Here $\xi_{k-1}^{\rm D}$ and $\xi_k^{\rm D}$ are the previous and
updated decoder states. The encoder $E_\phi$ and decoder $G_\phi$
together form the video codec. Their parameters, normalization
constants, and latent coordinate order are known at both ends.

The landing rule covers both additive and rectified-flow paths.
For the additive path used in image LTT~\cite{ltt}, $\alpha(\tau)=1$,
thus we have $\beta(\tau_k^\star)=\sqrt{R_k}$ and
$z_k(\tau_k^\star)=Y_k$. For linear rectified flow,
\begin{equation}
 \begin{aligned}
 \alpha(\tau)&=\tau,\qquad \beta(\tau)=1-\tau,\\
 \tau_k^\star&=\frac{1}{1+\sqrt{R_k}},\qquad
 z_k(\tau_k^\star)=\tau_k^\star Y_k .
 \end{aligned}                                   \label{eq:linearlanding}
\end{equation}

Conditional flow matching (CFM) learns $v_\theta$ by predicting the
path derivative $U_k(\tau)$ through the loss $\mathcal L_{\rm CFM}$ \cite{flowmatching}:
\begin{equation}
 \begin{aligned}
 \mathcal L_{\rm CFM}&=
 \E\!\left[w(\tau)
 \norm{v_\theta(Z_k(\tau),\tau;\cM_k)-U_k(\tau)}^2\right],\\
 U_k(\tau)&=\alpha'(\tau)X_k+\beta'(\tau)\epsilon_k .
 \end{aligned}                                   \label{eq:training}
\end{equation}
Here $\alpha'(\tau)$ and $\beta'(\tau)$ are the derivatives
of $\alpha(\tau)$ and $\beta(\tau)$ with respect to the
flow coordinate $\tau$, and $w(\tau)>0$ is a weighting function.
The expectation is over $(X_k,\cM_k)$,
$\tau$, and independent Gaussian noise $\epsilon_k$.
For linear rectified flow, $U_k(\tau)=X_k-\epsilon_k$.

\subsection{Causal Memory Across Video and Flow Time}
Flow memory $\cM_k$ allows cached features from preceding video units
to guide the flow reconstruction of unit $k$.
The network represents latents as tokens, the feature vectors
processed by its attention layers. Each token retains its video
position and receives a separate flow coordinate~\cite{diffusionforcing}.
Tokens from preceding units indexed by $j<k$ use the endpoint
coordinate $1$; current-unit tokens use the active coordinate $\tau$.

The flow memory $\cM_k$ stores \emph{cached features}, comprising
latent tokens and key-value (KV) features from a finite window of
preceding units, together with reliability indicators for those units.
If a unit cannot be reconstructed before playback, the corresponding
reliability indicator marks its substitute latent as concealed.
At each attention head, a current token $i$ attends to tokens
indexed by $\ell$, including cached tokens from preceding units
and tokens of the current unit:
\begin{equation}
 a_{i\ell}=\softmax_{\ell}\!\left(
 \frac{\mathbf Q_i^\top \mathbf K_\ell}{\sqrt{d_h}}+\Gamma_{i\ell}\right),
 \quad \mathbf H_i=\sum_\ell a_{i\ell}\mathbf V_\ell.             \label{eq:attention}
\end{equation}
Here $\mathbf Q_i$ is the query vector of token $i$, $\mathbf K_\ell$ and $\mathbf V_\ell$
are the key and value vectors of token $\ell$, and $d_h$ is the
query and key dimension. The weight $a_{i\ell}$ specifies the
contribution of token $\ell$ to the attention output $\mathbf H_i$; weights
sum to one over visible tokens. The mask $\Gamma_{i\ell}$ excludes
future units and permits attention within the fully acquired
current unit.

While the cached features in $\cM_k$ remain unchanged, the
receiver reuses the keys and values of preceding units at
every flow step~\cite{selfforcing}.
It recomputes the queries, keys, and values of the current
unit $k$ as its reconstruction state $z_k(\tau)$ evolves.
Once reconstruction reaches the endpoint $\widehat{X}_k = z_k(1)$,
the receiver evaluates the network using $\widehat{X}_k$ at
$\tau = 1$ to extract the KV features of unit $k$.
The KV features and reconstructed latent tokens of unit $k$
are added to memory to guide the reconstruction of subsequent units.
The receiver also saves the updated decoder state
$\xi_k^{\mathrm{D}}$. The stored flow memory and decoder states
form the \emph{cached states}, whose checkpoints are used for
repair when late data arrive.

\subsection{Packet Timing and Playback Constraints}
Packet arrival and receiver processing determine whether
reconstruction finishes before playback. Arrival time and
playback deadlines follow the same timeline as frame capture
at $n\Delta$, and processing durations are measured in seconds.
The latent $X_k$ becomes available after all frames
of $V_k$ have been captured and encoded. Let $T_k^{\rm enc}$
be the encoding duration. The latent $X_k$ is ready for
transmission at time $r_k$ as
\begin{equation}
 r_k=(m_k+q_k-1)\Delta+T_k^{\rm enc}.              \label{eq:ready}
\end{equation}
Here $(m_k+q_k-1)\Delta$ is the capture time of the last frame in $V_k$.
Each burst starts once $X_k$ is ready and the channel is free;
$e_{k,p}$ denotes the transmission end time of group $p$.

Let $D_{k,p}=1$ if group $p$ of unit $k$ is received with
successful header recovery and synchronization. Thus, the
noisy payload can be included in $Y_k$. Otherwise, $D_{k,p}=0$
and the group is treated as erased.
For a group with $D_{k,p}=1$, $L_{k,p}\geq0$ is the additional
delay after its transmission ends at $e_{k,p}$.
The group availability time $A_{k,p}$ and the complete
observation arrival time $A_k$ are
\begin{equation}
 A_{k,p}=\begin{cases}
 e_{k,p}+L_{k,p},&D_{k,p}=1,\\
 \infty,&D_{k,p}=0,
 \end{cases}
 \qquad A_k=\max_p A_{k,p}.                        \label{eq:arrival}
\end{equation}
Thus $Y_k$ becomes available when the last group arrives; if any
group is lost, $A_k=\infty$.
Let $B_{\rm play}$ be the fixed delay between frame capture and
scheduled playback. Frame $I_n$ is scheduled for display at
$n\Delta+B_{\rm play}$.
Since all frames in $V_k$ are reconstructed together, the deadline
$d_k^{\rm play}$ is the display time of its first frame:
\begin{equation}
 d_k^{\rm play}=m_k\Delta+B_{\rm play}.            \label{eq:deadline}
\end{equation}
Capturing the remaining $q_k-1$ frames consumes $(q_k-1)\Delta$
of the time available before playback.

We first describe sequential reconstruction with complete
observations and no late-data corrections. Let $b_k$ and
$f_k$ denote the processing start and completion times
of unit $k$, respectively.
Processing begins when $Y_k$ is available and reconstruction
of unit $k-1$ has finished:
\begin{align}
 b_k&=\max\{A_k,f_{k-1}\},\\
 f_k&=b_k+T_k^{\rm front}
       +\sum_{\ell=1}^{N_k}c_{k,\ell}
       +T_k^{\rm out}+T_k^{\rm commit},           \label{eq:service}
\end{align}
where $T_k^{\rm front}$ is the time required to prepare
the observation $Y_k$ and initialize the flow state
$z_k(\tau_k^\star)$.
The receiver then performs $N_k$ flow steps, with step $\ell$
taking $c_{k,\ell}$ seconds.
After the final flow step, decoding the reconstructed latent
$\widehat X_k$ into video unit $\widehat V_k$ takes
$T_k^{\rm out}$ seconds. The receiver then uses
$T_k^{\rm commit}$ seconds saving the updated flow memory
and decoder state $\xi_k^{\rm D}$ for subsequent units.
Reconstruction meets the playback deadline if
$f_k\leq d_k^{\rm play}$. Waiting and rebuilding cached states
consume the time available before playback even when the flow
coordinate $\tau$ does not increase.

Let $\widehat V_k^{\rm play}$ denote the frames actually displayed
for unit $k$, including substitute frames when reconstruction is
unavailable at the deadline. A causal policy $\pi$ selects receiver
actions using only information available at each decision.
Our objective is to minimize expected playback distortion:
\begin{equation}
 \begin{aligned}
 &\min_\pi\ \E\sum_k {\cal D}(V_k,\widehat V_k^{\rm play}),\\
 &\text{subject to}\quad
 \sum_k n_k\leq{\cal N},\qquad
 \sum_k C_k^{\rm extra}\leq{\cal B}.
 \end{aligned}                                   \label{eq:objective}
\end{equation}
Here ${\cal D}$ measures distortion between source and displayed
frames, ${\cal N}$ is the maximum total number of complex channel
uses, and ${\cal B}$ is the limit on total additional receiver
processing time, measured in seconds. The cost $C_k^{\rm extra}$
is the total extra processing time charged to unit $k$ for
corrections using late observations.
With the transmitted payload fixed, the receiver selects updates
to cached states and replay checkpoints subject to the playback
deadlines and the limit on total additional processing time.
\section{Receiver Coordination Across Video and Flow Time}
\label{sec:receiver}
The receiver reconstructs each video unit for scheduled playback and
retains cached features and decoder states for
correction when late observations arrive. We first describe
normal reconstruction and late correction, then give the method that
coordinates repair and replay subject to playback deadlines and limits
on additional processing time.

\subsection{Deadline-Aware Reconstruction}\label{subsec:complete}
At complete-arrival time $A_k$, the receiver obtains observation
$Y_k$ and effective noise variance $R_k$. The planned service time
$T_k^{\rm plan}$ includes state maintenance and reserved fallback
processing. Normal admission requires
\begin{equation}
 \max\{A_k,f_{k-1}\}+T_k^{\rm plan}\leq d_k^{\rm play},
 \qquad R_k\leq R_{\max}.                          \label{eq:normaladmit}
\end{equation}
For an admitted unit, the receiver holds flow memory $\cM_k$ fixed
and initializes $z_{k,0}$ by~\eqref{eq:landing}. On the grid
$\tau_{k,0}=\tau_k^\star<\cdots<\tau_{k,N_k}=1$, $z_{k,\ell}$
approximates $z_k(\tau_{k,\ell})$ after $\ell$ flow steps.
The Euler update~\cite{rectifiedflow} is, for $\ell=1,\ldots,N_k$,
\begin{equation}
 z_{k,\ell}=z_{k,\ell-1}
 +(\tau_{k,\ell}-\tau_{k,\ell-1})
 v_\theta(z_{k,\ell-1},\tau_{k,\ell-1};\cM_k).         \label{eq:euler}
\end{equation}
Selected flow states are saved as replay checkpoints. At the endpoint
$\tau=1$, the receiver decodes $\widehat X_k$, updates 
state $\xi_k^{\rm D}$ and flow memory, and holds $\widehat V_k$
until scheduled display.

If admission fails, playback repeats the most recently displayed frame.
If no frame has yet been displayed, the receiver uses a fixed
initialization image. The receiver also stores a concealed latent
estimate to maintain the decoder state and flow memory for subsequent
units. Fallback costs are included in the planned service time
$T_k^{\rm plan}$. Incomplete observations are buffered for possible
later updates to cached states.

\subsection{Video-Time Repair of Cached States and Flow-Time Replay}
\label{subsec:late}

\begin{figure}[!t]
\centering
\includegraphics[width=0.9\columnwidth]{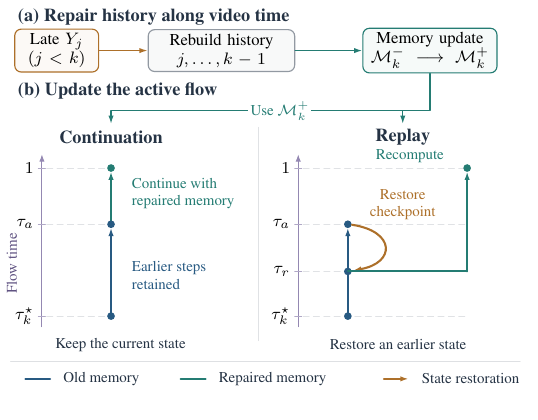}
\caption{Repair of cached states and flow replay.
(a) A late observation repairs cached states of earlier video units.
(b) Continuation keeps $z_k(\tau_a)$;
replay restores $z_k(\tau_r)$ at $\tau_r<\tau_a$.
Continuation and replay then advance the flow under repaired
flow memory $\cM_k^+$. Blue/teal denote computation using old/repaired flow memory;
ochre denotes state restoration.}
\label{fig:history_replay}
\end{figure}

\subsubsection{Rebuilding dependent cached states}
Suppose all groups of a concealed video unit $j<k$ arrive before unit $k$
is displayed, making $Y_j$ available. Repairing unit $j$ requires
rebuilding the later cached states that depend on the previous
estimate of unit $j$.
The receiver retains observations and checkpoints of flow memory,
decoder state, and flow trajectory over $W_{\rm hist}$ units.
From a valid checkpoint of cached states preceding unit $j$,
the receiver reconstructs unit $j$ using $Y_j$, then rebuilds
dependent cached states for units $j+1,\ldots,k-1$ in sequence.
The available observations and decoding settings are unchanged;
units with unavailable observations remain concealed.
As shown in Fig.~\ref{fig:history_replay}(a), rebuilding these
cached states replaces previous flow memory $\cM_k^-$ with
repaired flow memory $\cM_k^+$ and updates decoder state
$\xi_{k-1}^{\rm D}$. Previously displayed frames are not updated.
The active observation $Y_k$ and its channel-calibrated starting
coordinate $\tau_k^\star$ remain unchanged.

\subsubsection{Continuation and checkpoint replay}
The receiver evaluates a late observation after completing
a flow step. Let $s$ denote this decision time on the
frame-capture timeline, measured in seconds, and let $\tau_a$
denote the flow coordinate reached at that time.
Repaired flow memory $\cM_k^+$ changes
subsequent velocity evaluations, but the current flow state $z_k(\tau_a)$
was computed using old flow memory $\cM_k^-$. Figure~\ref{fig:history_replay}(b)
compares two ways to use $\cM_k^+$. \emph{Continuation} keeps
$z_k(\tau_a)$ and uses $\cM_k^+$ for the remaining flow steps.
\emph{Replay} restores an earlier flow state $z_k(\tau_r)$, with
$\tau_r<\tau_a$, and recomputes the flow from $\tau_r$ to
$\tau=1$ under $\cM_k^+$, replacing updates made with $\cM_k^-$.
Restoring the earlier flow state $z_k(\tau_r)$ is called
\emph{flow rollback}; continuation corresponds to $\tau_r=\tau_a$.
Returning to the initial state at $\tau_k^\star$ gives \emph{full restart}.
In the serial receiver, repairing cached states pauses
the flow at $\tau_a$.

\subsection{Deadline-Constrained Coordination}\label{subsec:admission}

\begin{figure}[t]
\hrule\vspace{3pt}
\textbf{Algorithm 1: Deadline-constrained repair of cached states and replay}
\vspace{3pt}\hrule
\begin{algorithmic}[1]
\REQUIRE Decision time $s$; current flow state and memory $(z_k(\tau_a),\cM_k^-)$;
complete late observation $(Y_j,R_j)$, $j<k$; retained observations
and checkpoints; deadline $d_k^{\rm play}$; remaining allowed
additional processing time $B_k^{\rm rep}$.
\STATE Retain the current reconstruction, flow memory, and decoder state until commitment.
\IF{$R_j\leq R_{\max}$ and a valid checkpoint of cached states preceding unit $j$ is available}
 \STATE Consider retained flow checkpoints $\tau_r<\tau_a$ and continuation $\tau_r=\tau_a$.
 \STATE Estimate $C_{\rm hist}$ and $C_{\rm active}$; retain candidates satisfying~\eqref{eq:replayadmit} and $C_{\rm extra}(\tau_r)\leq B_k^{\rm rep}$, using~\eqref{eq:extracost}.
 \IF{a feasible candidate exists}
  \STATE Select the smallest feasible $\tau_r$; keep the observations used for this correction unchanged.
  \STATE Pause the current flow at $\tau_a$; use $Y_j$ to reconstruct unit $j$ and rebuild dependent cached states through unit $k-1$, yielding $\cM_k^+$ and repaired decoder state $\xi_{k-1}^{\rm D}$.
  \STATE Restore $z_k(\tau_r)$, or keep $z_k(\tau_a)$ for continuation; integrate under $\cM_k^+$ to $\tau=1$.
  \STATE Decode $\widehat X_k=z_k(1)$ into $\widehat V_k$.
  \STATE If the correction finishes by $d_k^{\rm play}$, commit $\widehat V_k$, $\cM_k^+$, and updated decoder state $\xi_k^{\rm D}$.
  \STATE Add the extra time spent on this correction to $C_k^{\rm extra}$ and deduct the same amount from $B_k^{\rm rep}$.
 \ENDIF
\ENDIF
\STATE At $d_k^{\rm play}$, display the committed output, or use fallback if no output is available.
\end{algorithmic}
\vspace{3pt}\hrule
\end{figure}

Algorithm~1 evaluates the repair of cached states and flow replay
against the playback deadline and the remaining allowed additional
processing time.
Let $C_{\rm hist}(j,k)$ be the estimated time to reconstruct
unit $j$ and rebuild dependent cached states through unit $k-1$.
Let $C_{\rm active}(\tau_r)$ be the estimated time for flow-state
restoration at $\tau_r$, flow reconstruction from $\tau_r$ to $1$,
video decoding, state storage, and scheduling overhead.
Starting from decision time $s$, the correction requires
$C_{\rm hist}(j,k)+C_{\rm active}(\tau_r)$ seconds.
The correction finishes before the playback deadline if
\begin{equation}
 s+C_{\rm hist}(j,k)+C_{\rm active}(\tau_r)
 \leq d_k^{\rm play}.                             \label{eq:replayadmit}
\end{equation}
The video indices $j$ and $k$ specify the units
$j,\ldots,k-1$, of which cached states need to be rebuilt.
The checkpoint $\tau_r$ specifies where flow reconstruction
resumes: steps from $\tau_r$ to $\tau_a$ are recomputed using
repaired flow memory $\cM_k^+$, followed by the remaining steps to $\tau=1$.
Continuation uses $\tau_r=\tau_a$ and executes only the
remaining steps. The receiver needs to finish repairing
cached states and reconstructing unit $k$, including video
decoding and state storage, within the remaining time
$d_k^{\rm play}-s$.
If completing unit $k$ from $z_k(\tau_a)$ with previous flow memory
$\cM_k^-$ takes $C_{\rm base}(\tau_a)$ seconds,
the estimated additional cost $C_{\rm extra}(\tau_r)$ is
\begin{equation}
 C_{\rm extra}(\tau_r)=
 \big[C_{\rm hist}(j,k)+C_{\rm active}(\tau_r)
       -C_{\rm base}(\tau_a)\big]_+,              \label{eq:extracost}
\end{equation}
where $[x]_+=\max\{x,0\}$. The correction must also satisfy
$C_{\rm extra}(\tau_r)\leq B_k^{\rm rep}$, where $B_k^{\rm rep}$
is the remaining allowed additional processing time, measured in seconds.
Actual extra processing, including discarded work, accumulates in
$C_k^{\rm extra}$ after each operation.
Selecting the smallest feasible $\tau_r$ maximizes the flow interval
under repaired flow memory $\cM_k^+$ and reduces the discrepancy bound
in Section~\ref{subsec:trajectory}. Newly arriving observations are considered at subsequent decision times.
\section{Theoretical Analysis}\label{sec:theory}
The analysis supports two receiver decisions: which checkpoint to replay from and whether packet delivery leaves enough time to complete the correction. We first relate replay depth to the
trajectory discrepancy caused by updates to cached features.
We then combine correction cost with packet arrival statistics
to characterize timely-correction opportunities.

\subsection{Flow Discrepancy and Replay Depth}
\label{subsec:trajectory}
Updates to cached features change both information read by
attention and the weights assigned to it. At fixed
$z_k(\tau)$, flow coordinate $\tau$, query $\mathbf Q_i$, and
mask $\Gamma_{i\ell}$, let $\cJ_j$ index visible cached tokens
changed by repairing video unit $j$, including dependent tokens from
units $j+1,\ldots,k-1$. For small key and value perturbations
$(\delta\mathbf K_\ell,\delta\mathbf V_\ell)$ for indices
$\ell\in\cJ_j$, with other keys and values fixed, the attention
response is
\begin{align}
 \delta \mathbf H_i={}&\sum_{\ell\in\cJ_j}a_{i\ell}\delta \mathbf V_\ell \notag\\
 &+\sum_{\ell\in\cJ_j}a_{i\ell}(\mathbf V_\ell-\mathbf H_i)
 \frac{\mathbf Q_i^\top\delta \mathbf K_\ell}{\sqrt{d_h}}
 +O(\norm{\delta}^2),                             \label{eq:attresponse}
\end{align}
where $\delta$ collects the key and value perturbations.
In~\eqref{eq:attresponse}, the term involving
$\delta\mathbf V_\ell$ captures changes in cached content
under fixed attention weights; the term involving
$\delta\mathbf K_\ell$ captures changes in attention weights.
Appendix~\ref{app:attention} gives the derivation.

Updating the cached keys and values changes subsequent flow steps,
but the current flow state $z_k(\tau_a)$ still contains the effect of
previous flow memory $\cM_k^-$. To determine what replay can correct,
compare trajectories starting from the same state at $\tau_0$,
with $\tau_0=\tau_k^\star$ for a full reconstruction.
The reference trajectory $z_k^{\rm ref}$ uses repaired flow memory
$\cM_k^+$ over $[\tau_0,1]$. The trajectory $z_k^{\rm late}$ uses the old flow memory
$M_k^-$ until $\tau_a$ and the repaired flow memory
$M_k^+$ thereafter.

\begin{assumption}[State and memory sensitivity]\label{ass:sensitivity}
On a common region containing the compared trajectories, the ODE has
unique solutions that depend continuously on their initial states.
There exist nonnegative integrable functions $L_k(u)$
and $b_{k,j}(u)$ such that
\begin{align}
 \norm{v_\theta(z,u;\cM)-v_\theta(\widetilde z,u;\cM)}
 &\leq L_k(u)\norm{z-\widetilde z},                 \label{eq:statelip}\\
 \norm{v_\theta(z,u;\cM_k^-)-v_\theta(z,u;\cM_k^+)}
 &\leq b_{k,j}(u),                                \label{eq:conditionlip}
\end{align}
where~\eqref{eq:statelip} holds for both the previous flow memory
$\cM_k^-$ and the repaired flow memory $\cM_k^+$.
\end{assumption}

Here $b_{k,j}(u)$ bounds the velocity change caused by repairing
unit $j$, and $L_k(u)$ controls the amplification of an
existing state difference. The amplification factor from flow
coordinate $u$ to $\tau\geq u$ is
\begin{equation}
 \Phi_k(\tau,u)=
 \exp\!\left(\int_u^\tau L_k(\sigma)\,\dd\sigma\right).
 \label{eq:phi}
\end{equation}

\begin{theorem}[Trajectory discrepancy under checkpoint replay]
\label{thm:late}
Under Assumption~\ref{ass:sensitivity}, restore the state
$z_k^{\rm late}(\tau_r)$ at a checkpoint
$\tau_r\in[\tau_0,\tau_a]$ and solve~\eqref{eq:ode} with
repaired flow memory $\cM_k^+$ from $\tau_r$ to $1$.
The replay trajectory $z_k^{\rm replay}$ satisfies
\begin{equation}
 \begin{aligned}
 \norm{z_k^{\rm replay}(1)-z_k^{\rm ref}(1)}
 &\leq \mathcal U_{k,j}(\tau_r),\\
 \mathcal U_{k,j}(\tau_r)&:=
 \int_{\tau_0}^{\tau_r}\Phi_k(1,u)b_{k,j}(u)\,\dd u .
 \end{aligned}
 \label{eq:replaybound}
\end{equation}
\end{theorem}

The discrepancy bound $\mathcal U_{k,j}(\tau_r)$ accumulates
velocity differences caused by previous flow memory $\cM_k^-$
before $\tau_r$, weighted by their amplification toward
the reconstruction endpoint $\tau=1$. Continuation corresponds
to $\tau_r=\tau_a$. Replaying from an earlier checkpoint removes
the contribution of $[\tau_r,\tau_a]$ from the continuation bound
$\mathcal U_{k,j}(\tau_a)$; returning to $\tau_0$ recovers
the reference trajectory $z_k^{\rm ref}$.
Since the integrand is nonnegative, the earliest feasible checkpoint
minimizes $\mathcal U_{k,j}(\tau_r)$ among the available candidates.
This supports the selection rule in Algorithm~1.
Appendix~\ref{app:replay} gives the proof and constructs
the velocity-perturbation bound $b_{k,j}(u)$.

\subsection{Packet Completion and Timely Correction}
\label{subsec:packettheory}
The benefit of replay depends on the delay of the complete late
observation arrivals. Video-time indices $j,k$ specify the video units
$j,\ldots,k-1$ whose cached states need to be rebuilt,
while checkpoint $\tau_r$ specifies where flow reconstruction
resumes. The combined cost of repairing these cached states
and reconstructing unit $k$ determines the latest useful
arrival time. Packet delay and loss determine the
probability of completing reception before that time.
For late observation $Y_j$ correcting an unplayed video unit $k>j$,
the processing cost is
\begin{equation}
 \begin{aligned}
 C_{j,k}(\tau_r;\mathcal H)=
 {}&C_{\rm hist}(j,k;\mathcal H)
 + C_{\rm active}(\tau_r;\mathcal H).
 \end{aligned}                                   \label{eq:fixedcost}
\end{equation}
Here $C_{\rm hist}$ covers reconstruction of unit $j$ and
repair of dependent cached states through unit $k-1$.
The cost $C_{\rm active}$ covers flow-state restoration at
$\tau_r$, the remaining flow steps, video decoding, and state
storage, as defined in Section~\ref{subsec:admission}.
The conditioning information $\mathcal H$ fixes effective
channel variances, transmission end times, and processing costs.
The latest useful arrival time is
$T_r=d_k^{\rm play}-C_{j,k}(\tau_r;\mathcal H)$.
Let $t_{\min}$ be the time after unit $j$ has been concealed
because $Y_j$ was incomplete. With a valid checkpoint of cached
states preceding $j$ and reserved receiver service, correction
starts at complete arrival $A_j$ and finishes before playback
if $t_{\min}<A_j\leq T_r$.

The complete-arrival cumulative distribution function (CDF)
$F_{A_j}(a\mid\mathcal H)$ gives the probability that all $M_j$
payload groups of unit $j$ arrive by time $a$. For group $p$,
$p_{j,p}(\mathcal H)$ is its erasure probability, $e_{j,p}$ its
transmission end time, and $F_{j,p}(\cdot\mid\mathcal H)$ the
CDF of the additional delay $L_{j,p}$ conditional on successful
delivery $D_{j,p}=1$. For conditionally independent group
deliveries and delays,
\begin{equation}
 F_{A_j}(a\mid\mathcal H)=
 \prod_{p=1}^{M_j}
 [1-p_{j,p}(\mathcal H)]\,
 F_{j,p}(a-e_{j,p}\mid\mathcal H).                \label{eq:completioncdf}
\end{equation}
For dependent groups, the above product
is replaced by the joint probability that all groups arrive
by time $a$, conditional on $\mathcal H$.

\begin{proposition}[Timely-correction opportunity]\label{prop:admit}
Suppose $R_j\leq R_{\max}$ and
$C_{\rm extra}(\tau_r)\leq B_k^{\rm rep}$.
Thus, observation $Y_j$ is supported and the correction satisfies
the limit on additional processing time.
With a valid checkpoint of cached states preceding unit $j$
and receiver service reserved for the correction, the
probability that $Y_j$ becomes complete after $t_{\min}$ and
correction finishes by $d_k^{\rm play}$ is
\begin{align}
 P_{\rm adm}(\tau_r\mid\mathcal H)
 =\big[&
 F_{A_j}(T_r\mid\mathcal H)
 \notag\\[-1mm]
 &-F_{A_j}(t_{\min}\mid\mathcal H)\big]_+.             \label{eq:admitprob}
\end{align}
\end{proposition}
The CDF difference in~\eqref{eq:admitprob} counts complete
arrivals $A_j$ in $(t_{\min},T_r]$; $[\cdot]_+$ gives zero
when this arrival window is empty.
The proof is given in Appendix~\ref{app:admission}.
Together, \eqref{eq:replaybound} and~\eqref{eq:admitprob}
describe the replay tradeoff. An earlier checkpoint reduces
the discrepancy bound $\mathcal U_{k,j}(\tau_r)$ but generally
increases $C_{\rm active}$, moving
the latest useful arrival time $T_r$ earlier and narrowing
the usable arrival window. A larger repair cost $C_{\rm hist}$
also moves $T_r$ earlier. Thus, checkpoint selection accounts
for both the correction of previous flow steps and the time
left by wireless delivery to complete that correction.
\section{Experimental Results}\label{sec:results}
In what follows, Section~\ref{subsec:transmission_results} establishes reconstruction
performance.
Section~\ref{subsec:replay_results} examines the quality gain and
computation cost of integrating late observations across video and flow
positions. Section~\ref{subsec:theory_results} connects these effects
to the attention and trajectory analysis. Finally,
Section~\ref{subsec:deadline_results} evaluates whether packet delivery
and receiver processing allow correction before playback.

\begin{figure*}[!t]
\centering
\includegraphics[width=0.92\textwidth]{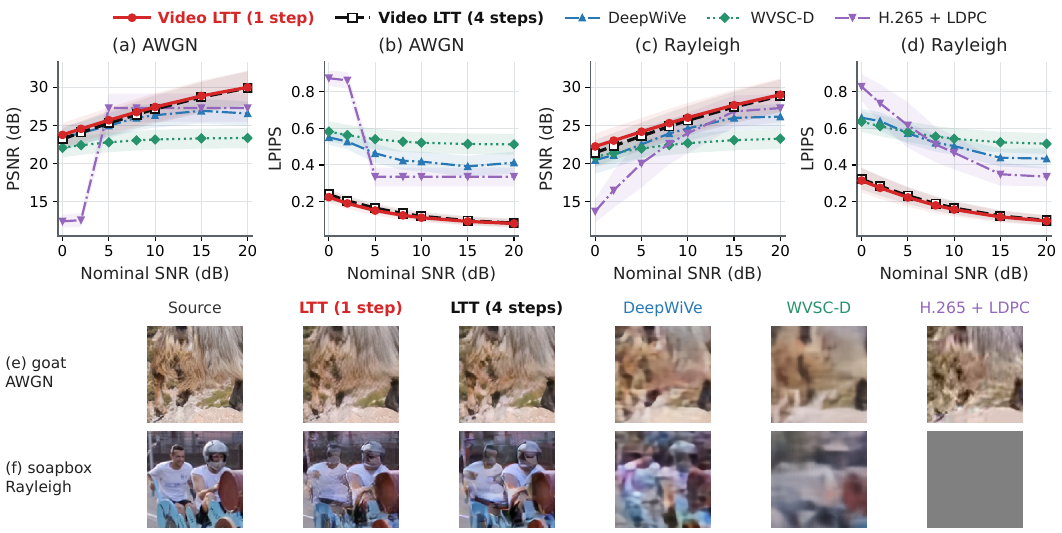}
\caption{Wireless reconstruction using the same number of transmitted complex symbols.
(a) to (d)
PSNR/LPIPS over 12 videos and three seeds; bands are video-level 95\%
intervals. (e), (f) Identical source-selected crops at 10~dB:
\emph{goat} in AWGN and \emph{soapbox} in Rayleigh
fading channels with $|h|^2\approx0.10$.
H.265 uses gray concealment after decoding failure.}
\label{fig:reconstruction_quality}
\end{figure*}

\subsection{Experimental Setup}
\label{subsec:experimental_setup}
We compare reconstruction methods using the same number of transmitted
complex symbols and paired channel realizations, and evaluate late-information integration
under the same experimental settings. Videos are drawn from
DAVIS~\cite{davis2017}, resized and center-cropped to $480\times832$
pixels. Reconstruction uses 33 frames from each of 12 sequences.
The late-update experiments use 81 frames from each of six sequences
to evaluate both the current and following video units. Six additional
sequences, disjoint from the test videos, calibrate processing-time
bounds for checkpoint selection.

\subsubsection{Methods and communication settings}
Video LTT uses the frozen Wan2.1 1.3B backbone and codec~\cite{wan}.
The first video unit contains 9 frames and subsequent units contain 12 frames.
The one-step and four-step receivers share transmitted latents, noisy
observations, causal KV caching, and a null text condition. Latent
amplitudes use a fixed scale calibrated on eight separate training
sequences. The baselines are frozen DeepWiVe~\cite{deepwive}, a
pretrained WVSC-D core reproduction~\cite{wvscd}, and
H.265/HEVC~\cite{hevc} with quadrature phase-shift keying (QPSK) and
low-density parity-check (LDPC) coding. DeepWiVe uses an AWGN-trained
model adapted to causal operation without feedback, with zero-forcing
equalization and nominal-SNR conditioning. WVSC-D uses minimum
mean-square error (MMSE) equalization and gain-aware compensation.
H.265 uses causal per-unit rate control, with all encoding searches
and soft decoding included in its processing time.

All methods use 450048 complex symbols per 33-frame video, including
headers and padding; the 81-frame experiments use 1050112 symbols.
AWGN has $h_k=1$. Unless otherwise specified, Rayleigh fading uses
$h_k=h$ throughout each video, with $h\sim\mathcal{CN}(0,1)$. Receiver CSI is perfect,
and instantaneous transmitter CSI is unavailable. The noise variance
is $N_0=10^{-\mathrm{SNR}/10}$ relative to unit symbol power. With this
fixed scaling, Video LTT has a measured mean symbol power of 1.032.
The baselines normalize each stream to unit mean power.
Let $L_{\mathrm c}$ denote the number of consecutive
video units sharing one channel gain.
Table~\ref{tab:channel_coherence} compares a gain fixed over all
seven units ($L_{\mathrm c}=7$) with independent gains redrawn
every two units ($L_{\mathrm c}=2$) or every unit ($L_{\mathrm c}=1$).

\subsubsection{Evaluation metrics and timing}
Reconstruction is evaluated at SNRs of 0, 2, 5, 8, 10, 15, and 20~dB; the late-update and mechanism experiments use 0, 10, and 20~dB.
Reconstruction uses three random seeds, while the late-update
experiments use two,
leading to 216 scenarios in the main late-update study.
Peak signal-to-noise ratio (PSNR)
measures pixel fidelity, and learned perceptual image patch similarity
(LPIPS)~\cite{lpips} measures perceptual distance; higher PSNR and lower
LPIPS indicate better reconstruction. For deadline-constrained
evaluation, displayed PSNR scores the frames actually shown, with the
last frame repeated on a miss and a gray frame used for initialization.
All fades and decoding failures are included in the averages.

Processing times are measured on an NVIDIA A100 GPU with GPU
synchronization and include codec processing and state updates.
Ordinary reconstruction uses cached causal variational autoencoder
(VAE) decoding; repairing cached states includes full-prefix
decoding and state restoration. Warmup and evaluation overhead
are excluded. Seeds are averaged within each video, and videos
receive equal weight. Error bars and bands show 95\% bootstrap
confidence intervals obtained by resampling videos.

\subsection{Wireless Video Reconstruction Performance}
\label{subsec:transmission_results}
We first compare reconstruction quality using the same number of
transmitted complex symbols to establish the performance of Video LTT over noisy and
fading channels. The curves in Fig.~\ref{fig:reconstruction_quality}(a)
to (d) show that both one-step and four-step Video LTT achieve lower
LPIPS than DeepWiVe, WVSC-D, and H.265 over AWGN and Rayleigh fading
channels. At AWGN 10~dB, one-step Video LTT reaches 27.41~dB PSNR
and 0.1119 LPIPS, reducing LPIPS by 73.2\% relative to DeepWiVe
and 66.7\% relative to H.265. Its PSNR gains over DeepWiVe at 10~dB
are 1.07~dB in AWGN and 1.41~dB in Rayleigh fading. Video LTT also
exhibits a gradual change in reconstruction quality with SNR,
compared with the sharper decoding transition of H.265. The matched
crops in Fig.~\ref{fig:reconstruction_quality}(e) and (f) show how
these gains translate into visual quality. In AWGN channels,
Video LTT preserves finer fur and rock textures than the three
baselines. In Rayleigh fading channels, it preserves the shapes of people
and vehicles more clearly than DeepWiVe and WVSC-D; H.265 decoding
fails and results in gray concealment. The quantitative and visual
results demonstrate improved preservation of texture and structure.

We also examine the impacts of flow steps on
reconstruction quality to guide the receiver configuration used in
the subsequent experiments. One-step reconstruction achieves higher
PSNR at representative operating points in
Fig.~\ref{fig:reconstruction_quality}(a) and (c). Four-step
reconstruction achieves lower LPIPS in 48 of the 168
video/channel/SNR combinations after seed averaging, demonstrating
perceptual benefits from additional flow steps for individual videos.
The four-step configuration also provides intermediate checkpoints
for incorporating late observations at different flow positions.
These properties motivate the four-step configuration use in the following experiments,
which examine how arrival stage and replay depth affect the quality
gains from late-information integration.

\subsection{Repair of Cached States and Flow Replay}
\label{subsec:replay_results}\label{subsec:memory_results}
\begin{figure*}[!t]
\centering
\subfloat[AWGN channels.]{\includegraphics[width=0.34\textwidth]{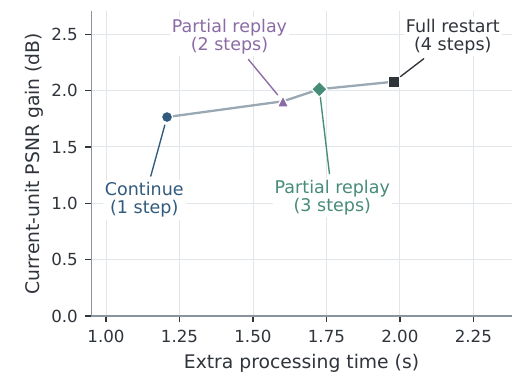}}
\hspace{0.02\textwidth}
\subfloat[Rayleigh fading channels.]{\includegraphics[width=0.34\textwidth]{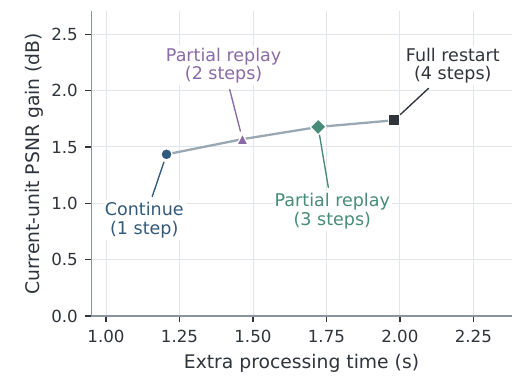}}\\[2pt]
\subfloat[Visual comparison for \emph{goat} in AWGN channels.]{\includegraphics[width=0.80\textwidth]{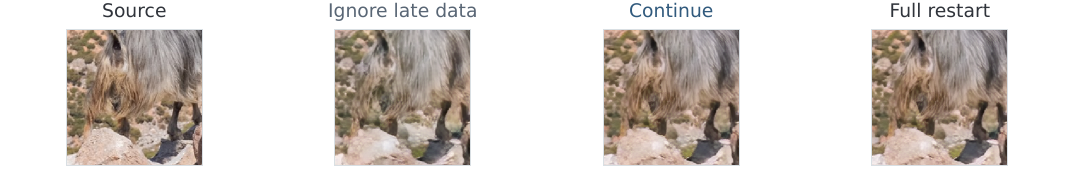}}
\caption{Late-information integration at 10~dB after three flow steps.
(a), (b) Current-unit PSNR gain versus extra processing time relative
to ignoring late data. Extra time includes cached-state repair and
current/next-unit processing.}
\label{fig:replay_tradeoff}
\end{figure*}

We evaluate whether an observation missing its own playback
deadline can improve a video unit undergoing reconstruction.
Figure~\ref{fig:replay_tradeoff} considers a complete observation of
the previous video unit arriving after three of the four flow steps
for the current unit. We compare ignoring this observation with
repairing cached states and then continuing or replaying the
current reconstruction. All branches use the same received observations,
and previously displayed frames remain unchanged. At 10~dB SNR,
repairing cached states followed by full restart increases
current-unit PSNR by 2.08~dB in AWGN and 1.74~dB in Rayleigh fading channels.
The matched crops in Fig.~\ref{fig:replay_tradeoff}(c) illustrate
the corresponding visual correction.

We next vary the replay depth to determine how much of this quality gain can be retained with less additional processing. After repairing
cached states, continuation executes the one remaining flow step,
partial replay executes two or three steps, and full restart executes all four.
In Fig.~\ref{fig:replay_tradeoff}(a), continuation achieves a 1.77~dB
gain with $1.21\,\mathrm{s}$ of extra processing, compared with 2.08~dB and
$1.98\,\mathrm{s}$ for full restart. It retains 85\% of the full-restart gain
while reducing extra processing time by 39\%. Partial replay provides
intermediate quality and computation costs. The results of Rayleigh fading channels in
Fig.~\ref{fig:replay_tradeoff}(b) exhibit the same ordering. Continuation
captures most of the full-restart gain, while deeper replay provides
further improvement at a higher processing cost.

\begin{table}[!t]
\caption{Effect of Distance Between Video Units on
Late-Information Integration}
\label{tab:history_distance}
\centering\footnotesize\setlength{\tabcolsep}{3pt}
\begin{tabular}{@{}lcccc@{}}
\toprule
Channel & \shortstack{History\\distance\\(units)} & \shortstack{Current-unit\\gain (dB) $\uparrow$} & \shortstack{Next-unit\\gain (dB) $\uparrow$} & \shortstack{Extra time\\(s) $\downarrow$} \\
\midrule
AWGN & 1 & \textbf{2.079} & \textbf{0.091} & \textbf{1.98} \\
AWGN & 2 & 0.074 & 0.022 & 3.09 \\
AWGN & 4 & 0.023 & 0.019 & 5.03 \\
\midrule
Rayleigh & 1 & \textbf{1.736} & \textbf{0.069} & \textbf{1.98} \\
Rayleigh & 2 & 0.060 & 0.012 & 3.09 \\
Rayleigh & 4 & 0.007 & 0.010 & 5.03 \\
\bottomrule
\end{tabular}

\par\smallskip\raggedright\scriptsize
Distance $k-j$ is measured in video units.
Gains and extra time are relative to ignoring the late observation;
extra time includes cached-state repair and current/next-unit processing.
Bold values are best within each channel.
\end{table}

To identify the most valuable late observations for repairing cached states,
Table~\ref{tab:history_distance} varies the distance between the late
and current video units while fixing the action to full restart.
At AWGN channels with 10~dB SNR, increasing this distance from one to two and four units
reduces the current-unit gain from 2.079 to 0.074 and 0.023~dB,
respectively. The extra processing time increases from 1.98 to 3.09
and $5.03\,\mathrm{s}$ as more dependent cached states are rebuilt. Rayleigh fading
exhibits the same trend. Repairing the previous unit also improves
the next unit by 0.091~dB in AWGN and 0.069~dB in Rayleigh fading channels,
showing that the corrected context benefits subsequent reconstruction.
Among the tested distances, repairing the immediately preceding
unit leads to the largest current-unit gain and requires the least
extra processing.

We next examine whether late observations remain
useful when different video units experience different channel gains.
Table~\ref{tab:channel_coherence} compares the whole-video reference
($L_{\mathrm c}=7$) with a gain redrawn every two units
($L_{\mathrm c}=2$) or every unit ($L_{\mathrm c}=1$).
With these varying channels, continuation improves current-unit
PSNR by 1.47--1.72~dB, and full restart provides 1.80--2.02~dB.
These gains are comparable to the respective 1.43 and 1.74~dB
gains under the whole-video reference.
The results show that repairing cached states remains beneficial
when channel quality changes across video units.

\begin{table}[!t]
\caption{Effect of Channel Variation
across Video Units}
\label{tab:channel_coherence}
\centering
\footnotesize
\setlength{\tabcolsep}{4pt}
\begin{tabular}{@{}ccc@{}}
\toprule
Channel gain $h_k$
&
\shortstack{Repair +\\continuation}
&
\shortstack{Repair +\\full restart}
\\
\midrule
\shortstack{Fixed over the whole video\\($L_{\mathrm c}=7$)}
&
\shortstack{$1.434$\\$[0.719,\,2.414]$}
&
\shortstack{$1.736$\\$[0.961,\,2.807]$}
\\[2pt]
\shortstack{Redrawn every two units\\($L_{\mathrm c}=2$)}
&
\shortstack{$1.715$\\$[0.862,\,2.890]$}
&
\shortstack{$2.025$\\$[1.138,\,3.250]$}
\\[2pt]
\shortstack{Redrawn every unit\\($L_{\mathrm c}=1$)}
&
\shortstack{$1.474$\\$[0.745,\,2.685]$}
&
\shortstack{$1.801$\\$[1.030,\,3.044]$}
\\
\bottomrule
\end{tabular}%
\par\smallskip
\raggedright
\scriptsize
Current-unit PSNR gains (dB) relative to ignoring
late observations. Brackets show video-level 95\% bootstrap
confidence intervals.
\end{table}

\subsection{Attention Sensitivity and Flow Discrepancy}
\label{subsec:theory_results}
To explain how updates to cached features produce the preceding
reconstruction gains, we examine their effect on attention,
flow velocity, and the reconstructed endpoint. These experiments
connect late-information integration to the analysis in
Section~\ref{subsec:trajectory}.

\begin{table}[!t]
\caption{Accuracy of First-Order Attention Prediction}
\label{tab:attention_prediction}
\centering\footnotesize\setlength{\tabcolsep}{3pt}
\begin{tabular}{@{}l@{\hspace{1.5em}}r@{}}
\toprule
Prediction terms & Relative error (\%) $\downarrow$ \\
\midrule
Content only (Value term) & 51.19 \\
Weights only (Key term) & 66.92 \\
\textbf{Both terms in~\eqref{eq:attresponse}} & \textbf{1.36} \\
\bottomrule
\end{tabular}

\par\smallskip\raggedright\scriptsize
Relative error is residual RMS divided by measured-change RMS.
All predictions use the same measured joint attention change.
\end{table}

\begin{figure}[!t]
\centering
\subfloat[Flow velocity.]{\includegraphics[width=0.49\columnwidth]{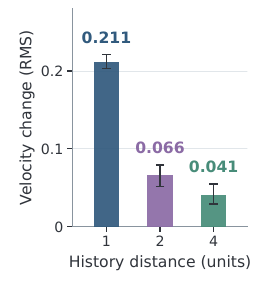}}
\hfill
\subfloat[Endpoint discrepancy.]{\includegraphics[width=0.49\columnwidth]{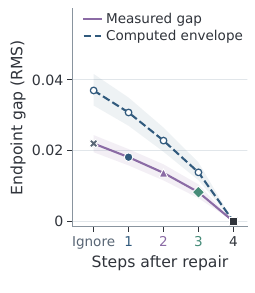}}
\caption{Effect of repaired flow memory.
(a) RMS velocity change at fixed flow state and position versus
video-unit distance $k-j$.
(b) Endpoint discrepancy after updating cached features following
the third flow step, relative to a reference using repaired flow
memory throughout.}
\label{fig:attention_flow}
\end{figure}

\begin{figure*}[!t]
\centering
\subfloat[Complete reception.]{\includegraphics[width=0.3\textwidth]{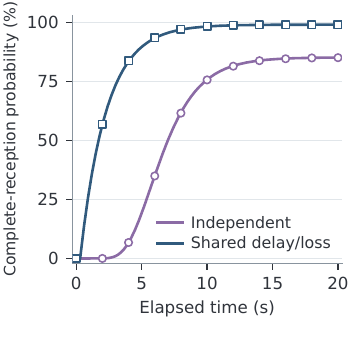}}
\hspace{0.015\textwidth}
\subfloat[Timely correction.]{\includegraphics[width=0.3\textwidth]{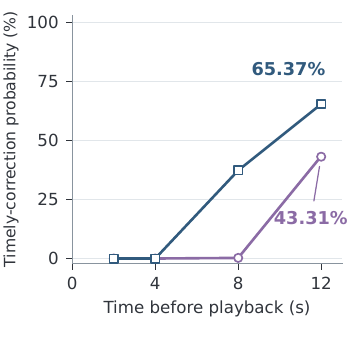}}
\hspace{0.015\textwidth}
\subfloat[Deadline-feasible action.]{\includegraphics[width=0.3\textwidth]{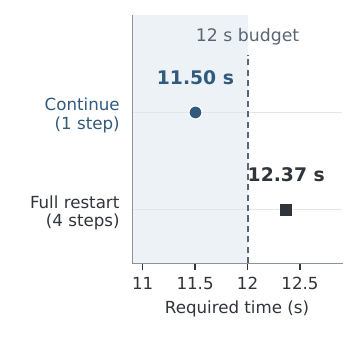}}
\caption{Packet completion and timely correction.
(a) Complete-reception probability versus time since transmission starts.
(b) Timely-correction probability with previous-unit repair and
continuation after three flow steps in AWGN at 10~dB, allowing
$3\,\mathrm{s}$ of additional processing. Available time is measured from
$t_{\min}=1\,\mathrm{s}$. Lines and markers in (a), (b) denote analysis and
simulation. (c) Required time before playback for continuation and
full restart.}
\label{fig:packet_opportunity}
\end{figure*}
We first test whether~\eqref{eq:attresponse} predicts the attention
change induced by updating cached keys and values. Queries and
current keys and values are held fixed, and corrections to cached
keys and values are multiplied by a perturbation scale $\eta$
at three layers and all four flow positions.
Table~\ref{tab:attention_prediction} compares predictions using the
value term, the key term, or both against the same measured attention
change. At $\eta=0.01$, the respective relative errors are 51.19\%,
66.92\%, and 1.36\%. The joint prediction also has a cosine
similarity of 0.99996 with the measured response. Both terms are thus
needed to capture how updates to cached features change the flow memory
content and its attention weights. The joint relative error increases
to 13.7\% at $\eta=0.1$ and 112.6\% at $\eta=1$, reflecting the nonlinear
response to larger corrections.

At network level, Fig.~\ref{fig:attention_flow}(a) compares velocities
computed at the same flow state with previous and repaired flow memory.
The root mean square (RMS) velocity changes, averaged over four
flow positions, are 0.211, 0.066, and 0.041 for distances of one,
two, and four video units, respectively. Updates to cached
features from more recent units therefore exert the strongest
influence on the active flow, consistent with their larger
reconstruction gains in Section~\ref{subsec:replay_results}.

Finally, Fig.~\ref{fig:attention_flow}(b) evaluates how replay
removes the effect of computation performed before the cached
features are updated. The reference uses repaired flow memory from
the start of the flow, with the same received observation and
initial flow state. Averaged over distances of one, two, and four video units,
the endpoint discrepancy is 0.0220 when the late observation is ignored.
Continuation reduces it to 0.0181, and replaying two or three steps
reduces it to 0.0137 or 0.0082, respectively. Full restart reproduces
the reference endpoint. The a posteriori Euler triangle envelope,
computed from measured differences in flow states and flow memory, follows this
decreasing trend. These results support Theorem~\ref{thm:late}:
replay replaces computation based on previous flow memory and progressively
reduces its residual influence on the reconstructed flow state.

\subsection{Packet Completion and Deadline-Constrained Replay}
\label{subsec:deadline_results}

The previous experiments establish the quality gains from late
observations. We evaluate whether complete observations arrive
early enough and whether correction can finish before playback
within the allowed additional processing time.
To validate~\eqref{eq:completioncdf} and~\eqref{eq:admitprob}, we divide
150016 symbols into 4, 16, or 64 groups, with erasure probabilities
of 0, 1\%, and 5\% and mean exponential delays of 0.5, 2, and $6\,\mathrm{s}$.
Each of the 54 settings uses $10^5$ Monte Carlo trials.
Independent and common-shock delivery have the same group marginals
and are independent of physical fading; common-shock delivery
shares delay and erasure events across groups.

Figure~\ref{fig:packet_opportunity}(a) shows that shared delivery
increases the probability of complete reception, with the maximum
absolute difference of 0.00414 between analysis and simulation
across all tested settings. Figure~\ref{fig:packet_opportunity}(b)
then reserves time for repairing cached states and continuing
reconstruction after three flow steps.
For the 16-group setting with 1\% erasure and $2\,\mathrm{s}$ mean delay,
timely-correction probabilities at $12\,\mathrm{s}$ available time are 43.31\%
under independent delivery and 65.37\% under a common shock.
The largest per-video difference between analytical and simulated
probabilities is 0.00506. These results validate the usable arrival
window determined by repair and reconstruction time, and the
probability that all groups arrive within that window.

We next evaluate checkpoint selection within the remaining playback
time and the limit on additional processing time. The policies are
to ignore, continue if feasible, fully restart if feasible, and
the earliest feasible replay selected by Algorithm~1. The test combines
216 scenarios with five arrival stages, remaining playback times
(slacks) of $\{0.5,1,2,3,5,8,12\}\,\mathrm{s}$, and limits on additional
processing time (credits) of $\{0,1,3,6,12\}\,\mathrm{s}$, yielding 37800 events
per policy. Processing-time bounds use componentwise maxima from
216 disjoint calibration scenarios plus a 10\% margin.
The observation of the next video unit arrives $3\,\mathrm{s}$ later, and
the playback deadline for that unit is $3\,\mathrm{s}$ after the deadline
of the current unit. Costs include the repair of cached states, replay,
decoding, state maintenance, and decision overhead.

\begin{table}[!t]
\caption{Controller Performance over the Full Test Grid}
\label{tab:controller}
\centering\footnotesize\setlength{\tabcolsep}{3pt}
\begin{tabular}{@{}lrrr@{}}
\toprule
Policy & Display & Extra cost & Repaired\\
& PSNR (dB) $\uparrow$ & (ms/event) $\downarrow$ & events (\%) $\uparrow$\\
\midrule
Ignore & 16.3865 & \textbf{0.000} & 0.000 \\
Continue if feasible & 16.4043 & 13.966 & \textbf{1.143} \\
Full restart if feasible & 16.3865 & 0.005 & 0.000 \\
Earliest feasible replay & \textbf{16.4049} & 15.443 & \textbf{1.143} \\
\bottomrule
\end{tabular}

\par\smallskip\raggedright\scriptsize
Means weight videos equally over all test settings.
All policies satisfy processing-time limits and meet deadlines for
admitted corrections. Current/next on-time fractions: 30.95\%/14.29\%.
Bold values are the best in each column.
\end{table}

Table~\ref{tab:controller} shows that the earliest feasible replay admits
corrections in 1.143\% of events and increases mean displayed PSNR
from 16.3865 to 16.4049~dB relative to ignore. In settings with
feasible correction, the current and following units gain 1.62
and 0.041~dB, respectively, at $1.35\,\mathrm{s}$ of extra processing.
Every admitted correction meets its playback deadline and the
limit on additional processing time. Full restart admits no
corrections in the tested grid.
Figure~\ref{fig:packet_opportunity}(c) explains why retaining
completed flow steps enables correction: for previous-unit repair,
the calibrated bounds require $12.37\,\mathrm{s}$ of remaining playback time
for full restart and $11.50\,\mathrm{s}$ for continuation after three flow
steps, accounting for both current and following playback deadlines.
With $12\,\mathrm{s}$ remaining before playback and a nonbinding limit on
additional processing time, continuation is feasible while full
restart is excluded.
\section{Conclusions}\label{sec:conclusion}
We proposed Video LTT for integrating late information in
flow-matching-based wireless video transmission. Channel-calibrated
landing connects received observations to the flow reconstruction
process. The receiver coordinates the repair of cached states in
video time with continuation or replay in flow time, selecting
corrections that meet playback deadlines and limits on additional
processing time.
The analysis relates replay depth to a bound on trajectory
discrepancy and characterizes timely-correction probabilities
under packet delay and loss.
Experiments over AWGN and Rayleigh fading channels demonstrate
improved perceptual quality using the same number of transmitted
complex symbols.
The results also show that repairing cached states of the immediately
preceding video unit provides the largest correction gains, while
continuation and partial replay enable quality improvements when
full restart violates the playback deadline or the limit on
additional processing time. These findings establish the
value of coordinating updates to cached states with ongoing flow
reconstruction to use wireless observations beyond their own
playback deadlines.
\appendices
\section{Conditional Landing and Transport}\label{app:landing}
\begin{lemma}[Conditional landing consistency]\label{lem:landing}
Fix a supported variance $R_k=r$ and flow memory $\cM_k=m$.
Conditional on $(m,r)$, suppose that $X_k$ follows the source
distribution used by the CFM path conditioned on memory $m$,
and that $\epsilon_k$ is standard Gaussian and independent of $X_k$.
If $\tau_k^\star$ satisfies~\eqref{eq:landing}, then
\begin{equation}
 \alpha(\tau_k^\star)Y_k\mid(m,r)
 \ \overset{d}{=}\
 Z_k(\tau_k^\star)\mid(m,r).                       \label{eq:landlaw}
\end{equation}
\end{lemma}

\begin{IEEEproof}[Proof of Lemma~\ref{lem:landing}]
Given memory $\cM_k=m$, variance $R_k=r$, and $X_k=x$,
\eqref{eq:landing} makes $\alpha(\tau_k^\star)Y_k$ and $Z_k(\tau_k^\star)$
Gaussian with mean $\alpha(\tau_k^\star)x$ and covariance
$\beta(\tau_k^\star)^2\mathbf I_{d_k}$. Averaging over the matched
distribution of $X_k$ gives~\eqref{eq:landlaw}.
\end{IEEEproof}

The expected training loss in~\eqref{eq:training} is minimized by
\begin{equation}
 v^\star(z,\tau;m)=\E[\alpha'(\tau)X_k+\beta'(\tau)\epsilon_k
 \mid Z_k(\tau)=z,\cM_k=m].                       \label{eq:optimalfield}
\end{equation}
Under the standard continuity-equation and ODE regularity conditions
for flow matching~\cite{flowmatching}, $v^\star$ transports the landing
distribution along $Z_k(\tau)\mid\cM_k=m$. At $\tau=1$,
$\alpha(1)=1$ and $\beta(1)=0$ recover the distribution of $X_k\mid\cM_k=m$.

\section{Derivation of the Attention Response}\label{app:attention}
\begin{IEEEproof}
With query $\mathbf Q_i$ and mask $\Gamma_{i\ell}$ fixed, let $g_\ell$
be the attention logit in~\eqref{eq:attention} for visible token $\ell$.
A key perturbation $\delta\mathbf K_\ell$ gives
$\delta g_\ell=\mathbf Q_i^\top\delta \mathbf K_\ell/\sqrt{d_h}$ for
$\ell\in\cJ_j$ and zero otherwise. The softmax expansion is
\[
 \delta a_{i\ell}=a_{i\ell}\!
 \left(\delta g_\ell-\sum_m a_{im}\delta g_m\right)
 +O(\norm{\delta}^2).
\]
Substituting this expansion into
$\delta \mathbf H_i=\sum_\ell a_{i\ell}\delta \mathbf V_\ell+
\sum_\ell \mathbf V_\ell\delta a_{i\ell}+O(\norm{\delta}^2)$
and using $\mathbf H_i=\sum_\ell a_{i\ell}\mathbf V_\ell$ gives
\[
 \delta \mathbf H_i=\sum_\ell a_{i\ell}\delta \mathbf V_\ell
 +\sum_\ell a_{i\ell}(\mathbf V_\ell-\mathbf H_i)\delta g_\ell
 +O(\norm{\delta}^2).
\]
Restricting perturbations to the repaired token indices $\cJ_j$
yields~\eqref{eq:attresponse}.
\end{IEEEproof}

\section{Trajectory Discrepancy and Replay}\label{app:replay}
\begin{IEEEproof}[Proof of Theorem~\ref{thm:late}]
Regard $z_k^{\rm replay}$ as following $z_k^{\rm late}$ up to
$\tau_r$ and using $\cM_k^+$ thereafter. Let
$e(\tau)=\norm{z_k^{\rm replay}(\tau)-z_k^{\rm ref}(\tau)}$,
with $e(\tau_0)=0$. Before $\tau_r$, add and subtract
$v_\theta(z_k^{\rm replay}(\tau),\tau;\cM_k^+)$ in the
velocity difference. Equations~\eqref{eq:conditionlip}
and~\eqref{eq:statelip} give
\[
 D^+e(\tau)\leq L_k(\tau)e(\tau)+b_{k,j}(\tau),
 \qquad \tau_0\leq\tau<\tau_r,
\]
where $D^+$ is the upper right Dini derivative. Gronwall gives
\[
 e(\tau_r)\leq\int_{\tau_0}^{\tau_r}
 \Phi_k(\tau_r,u)b_{k,j}(u)\,\dd u.
\]
After $\tau_r$, both trajectories use $\cM_k^+$, so
$e(1)\leq\Phi_k(1,\tau_r)e(\tau_r)$.
Substitution and the identity
$\Phi_k(1,\tau_r)\Phi_k(\tau_r,u)=\Phi_k(1,u)$
give~\eqref{eq:replaybound}. The cases $\tau_r=\tau_a$
and $\tau_r=\tau_0$ give continuation and recovery of the
reference trajectory, respectively.
\end{IEEEproof}

To construct $b_{k,j}(u)$, partition old and repaired memories
$\cM_k^-$ and $\cM_k^+$ into blocks $\mathbf m_\ell^-$ and
$\mathbf m_\ell^+$. Let $\mathcal A_{j,k}$ index blocks changed by
repairing unit $j$. Replace them one at a time, with blockwise
velocity Lipschitz bounds $B_{k,\ell}(u)$ uniform over the replacement
sequence and trajectory region. The triangle inequality gives
\begin{equation}
 b_{k,j}(u)=\sum_{\ell\in\mathcal A_{j,k}}
 B_{k,\ell}(u)\norm{\mathbf m_\ell^+-\mathbf m_\ell^-}.            \label{eq:envelope}
\end{equation}
\section{Packet Completion and Admission}\label{app:admission}
\begin{IEEEproof}[Proof of Proposition~\ref{prop:admit}]
By~\eqref{eq:arrival}, payload group $X_{j,p}$ is available by time $a$ if
$D_{j,p}=1$ and $L_{j,p}\leq a-e_{j,p}$. This event has conditional
probability $[1-p_{j,p}(\mathcal H)]F_{j,p}(a-e_{j,p}\mid\mathcal H)$.
Observation $Y_j$ is complete when all $M_j$ payload groups arrive.
Conditional independence across groups gives~\eqref{eq:completioncdf}.

With reserved service, arrival at $A_j=a>t_{\min}$ allows correction
by $d_k^{\rm play}$ exactly when
$a\leq T_r=d_k^{\rm play}-C_{j,k}(\tau_r;\mathcal H)$.
Thus, timely correction requires $t_{\min}<A_j\leq T_r$, with probability
$F_{A_j}(T_r\mid\mathcal H)-F_{A_j}(t_{\min}\mid\mathcal H)$ when
$T_r>t_{\min}$ and zero otherwise, yielding~\eqref{eq:admitprob}.
\end{IEEEproof}
Conditioning further on $A_j>t_{\min}$ divides
$P_{\rm adm}(\tau_r\mid\mathcal H)$ by
$1-F_{A_j}(t_{\min}\mid\mathcal H)$ when the denominator is positive.

\end{document}